\documentclass[amsmath,amssymb,aps]{revtex4-2}
\usepackage{graphicx}
\usepackage{xcolor}
\usepackage{dcolumn}
\usepackage{hyperref}
\begin{document}
	
	\title{A study of superfluid pairing gaps in neutron matter
		with chiral forces}
	
	\author{Prabin Thapa}
	\author{Francesca Sammarruca}
	\affiliation{Physics Department, University of Idaho,
		Moscow, ID 83844-0903}
	
	\date{\today}
	
		\begin{abstract}
		We carry out calculations of superfluid pairing gaps in neutron matter based on Bardeen--Cooper--Schrieffer (BCS) theory.  We consider the $^1$S$_0$, $^3$P$_0$, $^3$P$_1$, $^3$P$_2$ partial waves, and the coupled system $^3$PF$_2$, using chiral nucleon--nucleon potentials up to fifth order of the chiral perturbation theory~\cite{EMN17}. To calculate the pairing gaps, we employ the Khodel's method, which has been known to facilitate numerical stability. We perform convergence tests and determine that the method is robust. Pairing is found in the $^1$S$_0$, $^3$P$_0$, and $^3$P$_2$ channels, while the $^3$P$_1$ channel yields no gap. We discuss these findings in relation to the attractive or repulsive character of these partial waves as a function of density as well as the nature and quality of the potentials being employed. We start with the BCS approximation and then include three-neutron forces and in-medium corrections to the single-particle spectrum.
	\end{abstract}
	\maketitle

	\section{\label{intro}Introduction}
	
	The model of a dilute quantum gas can describe diverse systems and thus it can be applied in different areas of physics. At the low temperatures required to observe quantum phenomena in a dilute gas, the thermal de Broglie wavelength is large compared to the range of the interparticle potential and the exact form of the interaction becomes unimportant for the
	macroscopic properties of the system. For these reasons, results from the field of cold gases	can be used to describe systems such as neutron matter (NM) at subnuclear densities. 

	Among the features that NM shares with other interacting Fermi gases is the phenomenon of superfluidity. In analogy to superconductivity, Cooper pairs in a superfluid state form a collective ground state, with an energy gap opening at the Fermi surface. The gap is the energy required to break a Cooper pair and excite a fermion to a higher energy state. Essentially, two neutrons under a weak attractive interaction pair up and form a bosonic state, which is energetically favorable. Therefore, all neutrons end up forming Cooper pairs and a ground state develops with energy lower than the lowest normal state.

	Superfluid pairing in neutron star matter links microscopic nuclear forces to observable stellar responses~\cite{SC19}, such as neutrino emission, thermal evolution, and rotational dynamics. Thus, this phenomenon involves few- and many-body nuclear theory as well as astrophysical systems, making reliable calculations of pairing gaps an important part of the quantitative framework needed to connect fundamental properties of nuclear interactions to neutron star observables.

	Rapid cooling in the Cassiopeia~A neutron star has been widely interpreted as evidence for neutron superfluidity in the stellar interior through Cooper-pair breaking and formation processes~\cite{PPLS11}. Pulsar glitches are typically associated with the transfer of angular momentum from a superfluid component to the crust through vortex dynamics~\cite{AGHE12,HM15}. 

	Naturally, pairing in nuclear or neutron matter is highly channel and density dependent. At low density, the two-nucleon (2N) interaction in the $^1$S$_0$ state is attractive and generates the familiar gap relevant for the neutron star inner crust~\cite{GIFPS08}. As density increases, the $^1$S$_0$ interaction turns repulsive, and pairing is expected to shift to the triplet sector. In particular, the $^3$P$_2$ channel has received more attention than its neighboring  $^3$P$_0$ and $^3$P$_1$ channels, because of its relevance for the outer core~\cite{SC19}.

	For the singlet case, BCS results are in reasonable agreement with the maximum value of the gap of approximately 3 MeV at a neutron Fermi momentum around 0.8 fm$^{-1}$. In contrast, predictions can be quite different when one goes beyond the bare nucleon-nucleon (NN) potential in the BCS equation. As an example, in Ref.~\cite{BD17} the gap with the bare Argonne $v'_6$ potential and a free-particle spectrum is substantially different that the one obtained with the correlated basis functions (CBF) effective interaction and the Hartree-Fock spectrum. In Ref.~\cite{Gan22}, moving from basic BCS to diffusion Monte Carlo or auxiliary field diffusion, Monte Carlo simulations has a substantial impact both on size and location of the maximum pairing gap. 
	In Ref.~\cite{GPS14}, as well, the $^1$S$_0$ gap is strikingly different if calculated with the BCS approximation or diffusion Monte Carlo simulation.

	Model dependence is much stronger in P-waves. Considerable work has been done in recent years with pairing gaps in neutron matter from low to high density but often with contradictory results. In Ref.~\cite{Zuo08}, where the predictions are based on Argonne $v_{18}$ potential  supplemented by a phenomenological three-nucleon force (3NF), a huge enhancement of the pairing gap in $^3$PF$_2$ results from inclusion of 3NF. In Ref.~\cite{Dri17}, using sets of local and semilocal chiral potentials, the triplet gaps were found to be very sensitive to the interaction, chiral order, and the cutoff.

	Based on current literature, it seems appropriate to conclude that the impact of including 3NFs or other medium effects in calculations of, especially, the triplet pairing gap in neutron matter vary wildly, both quantitatively and qualitatively, depending on input specifications.

	With this work, we add to the existing body of results through a systematic investigation of pairing in S and P waves in neutron matter, using high-quality chiral potentials. In particular, we wish to make some definite statements that can move us forward for those cases that are presently most unclear. 

	The paper is organized as follows. In Sec.~\ref{bcs}, we review the gap equation which, in its simplest version, provides the pairing gap in a single two-neutron (2n) partial wave in the presence of a weakly attractive two-body potential. We present the 2n potentials adopted in this work (Sec.~\ref{2n}), and our solution strategy (Sec.~\ref{Khodel}), which is inspired by the Khodel's method~\cite{KKC96}. In Sec.~\ref{BCSres}, we proceed to present our baseline results for the singlet and triplet pairing gaps, whereas inclusion of 3NF and effective mass corrections are discussed in Sec.~\ref{Bey_BCS}. Our main takeaways are summarized in Sec.~\ref{Conc}.

	\section{\label{bcs}The BCS Equation} 

	In homogeneous matter, pairing in a given channel is described at the mean-field level by the BCS gap equation~\cite{MHF14,SC19},
	\begin{equation}
		\Delta(k) = -\frac{1}{\pi} \int_0^{\infty} dk'\,k'^2\,v(k,k')\,
		\frac{\Delta(k')}{\sqrt{\xi(k')^2 + \Delta(k')^2}},
		\label{eq:gap}
	\end{equation}
	where $v(k,k')$ is the partial-wave matrix element of the NN interaction and $\xi(k) = \varepsilon(k) - \mu$ is the single-particle energy relative to the chemical potential~$\mu$, which we identify with the Fermi energy, $\varepsilon(k_F)$. With free single-particle spectrum, the Fermi momentum $k_F$ fixes the relevant density scale and the quantity of primary interest is the pairing gap at the Fermi momentum, $\Delta(k_F)$. Notice that angular dependences have been averaged out.

	From Eq.~(\ref{eq:gap}), it is clear that a nonzero self-consistent solution requires net attraction around Fermi surface, the degree of which is determined by the quantum numbers of the two-body state. 

		\subsection{\label{2n}The input two-neutron interaction} 

		For the two-body interaction, $v(k,k')$ in Eq.~(\ref{eq:gap}), we use the chiral NN potentials at  N$^2$LO, N$^3$LO, and N$^4$LO from Ref.~\cite{EMN17}. The highest-order member of this family of potentials reproduces nearly 5000 proton-proton (pp) and neutron-proton (np) data with the outstanding $\chi^2$/datum of 1.15. The potentials are constructed consistently with respect to power counting and regularization procedure. They are nonlocal and generally soft. The long-range part of the interaction is fixed by $\pi N$ low-energy constants as determined by the very accurate analysis of Ref.~\cite{Hof15}.

		Convergent iteration of the potential in nonperturbative Lippmann-Schwinger equation requires cutting off high-momentum
		components, which is accomplished through the application of the non-local regulator function:
		\begin{equation}
			f(p', p) = exp\left[-\left(\frac{p'}{\Lambda}\right)^{2n} - \left(\frac{p}{\Lambda}\right)^{2n} \right] \; ,
			\label{cut}
		\end{equation}
		where $p$ and $p'$ are the final and initial nucleon momenta in their center-of-mass system, and $n =$ 2.
		From this family of potentials, we choose the softest version, with cutoff parameter $\Lambda = 450$~MeV.

		\subsection{\label{Khodel}Khodel's Method} 

		A direct numerical iteration of Eq.~(\ref{eq:gap}) can become unstable, because the kernel develops a sharp peak near the Fermi surface due to small size of the pairing gap~\cite{KKC96}. The Khodel's method overcome this problem by separating the smooth momentum dependence of gap function from its value at the Fermi surface. With the help of an auxiliary function, the problem recasts in a form that is much better positioned for numerical solutions~\cite{KKC96,MHF14}. 

		For channels where the tensor force couples two orbital angular momenta, as in the case of $\mathrm{^3P_2\!-\!^3F_2}$, the gap function and interaction term takes the form $\Delta_{\ell}^j(k)$ and $V_{{\ell \ell'}}^j (k,k')$, respectively. Consequently, Eq.~(\ref{eq:gap}) generalizes to a set of coupled integral equations. Khodel's separation of the interaction into a Fermi-surface-dominated separable piece and a remainder that vanishes at the Fermi surface for any momentum, $W_{\ell \ell'}(k, k')$, can still be applied to remove the quasi-singularity of the kernel. The resulting shape function acquires two additional channel indices, $\chi_{\ell}^{\ell_1 \ell_2}(k)$, and the algebraic and integral parts of the problem are coupled through a matrix with coefficients $D_{\ell \ell'}$ rather than through the single scalar $\Delta_F$ of the uncoupled case~\cite{F16}. 

		In some works, stability with the Khodel's method was found problematic, and the solution was approached with other techniques, such as the Broyden's method~\cite{Dri17}. In Ref.~\cite{PG26}, the authors present a new way of recasting and solving the BCS equation(s). We, on the other hand, find that a careful implementation of Khodel's method, paying special attention to the number and distribution of integration points around the Fermi momentum, yields rapid convergence. To provide the interested reader with a self-contained article, the details of our iteration scheme are given in the Appendix.

	\section{\label{BCSres}Baseline results and discussion} 

		\subsection{\label{Pairing_uncoup}Pairing gaps in uncoupled channels} 

		\begin{figure}[h]
			\centering
			\includegraphics[width=0.5\textwidth]{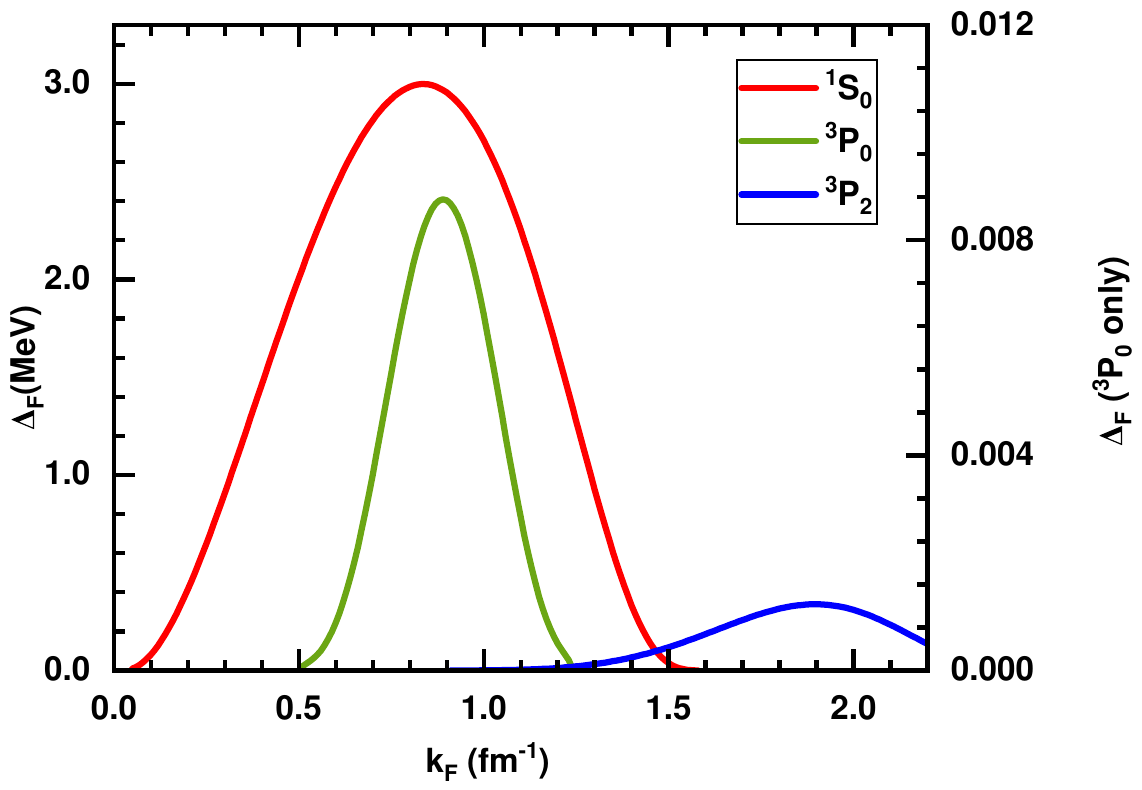}
			\caption{Pairing gap as a function of the neutron Fermi momentum for uncoupled singlet and triplet channels. The vertical axis on the right applies only to the $^3$P$_0$ channel.}
			\label{Uncoup_channel_N3LO}
    	\end{figure}
    
		For the purpose of establishing a clean baseline, we first performed calculations in the uncoupled channels $^1$S$_0$, $^3$P$_0$, $^3$P$_1$, and $^3$P$_2$.  Figure~\ref{Uncoup_channel_N3LO} presents the corresponding results, obtained using a single potential N$^3$LO-450~\cite{EMN17}, to isolate the partial-wave dependence.
	
		As discussed in the Introduction, the relatively large $^1$S$_0$ pairing gap, which peaks at $k_F \approx$ 0.8-0.9 fm$^{-1}$ is well established in both earlier and more recent studies~\cite{KKC96, DRDDWPC16, MHF14}. The gap increases from very low Fermi momenta, reaches a maximum of about 3 MeV, and closes near $k_F \approx$ 1.5 fm$^{-1}$ as the $^1$S$_0$ interaction transitions from attractive to repulsive. This range of Fermi momenta is relevant to the inner crust of neutron star, where $^1$S$_0$ pairing becomes the dominant mechanism for superfluidity~\cite{HM15}. 
	
		Of the $\mathrm{^3P_J}$ channels, with J = 0, 1, 2, the J=0 and J=1 cases are less favorable for pairing. While the $^3$P$_0$ interaction is weakly attractive at low energies but becomes repulsive just before a laboratory energy of 200 MeV, the $^3$P$_1$ interaction remains repulsive throughout the energy range of interest. We find that the $^3$P$_0$ channel contributes a small but nonzero pairing gap over an intermediate density window, see Fig.~\ref{Uncoup_channel_N3LO}, vertical axis on the right-hand side.
	
		Next, remaining within the BCS scheme, we  assess the theoretical uncertainty arising from truncation at three consecutive, internally consistent chiral orders, N$^2$LO, N$^3$LO, and N$^4$LO, with the same cutoff parameter $\Lambda$ = 450 MeV throughout. We do not start from leading (LO) and next-to-leading (NLO) orders, which, as is well known, can at best produce a very crude picture of the nuclear force. It's useful to recall, though, that the LO one-pion exchange (1PE) already generates the tensor force that binds the deuteron and impacts peripheral partial waves.
	
		\begin{figure}[h]
			\centering
			\includegraphics[width=0.5\textwidth]{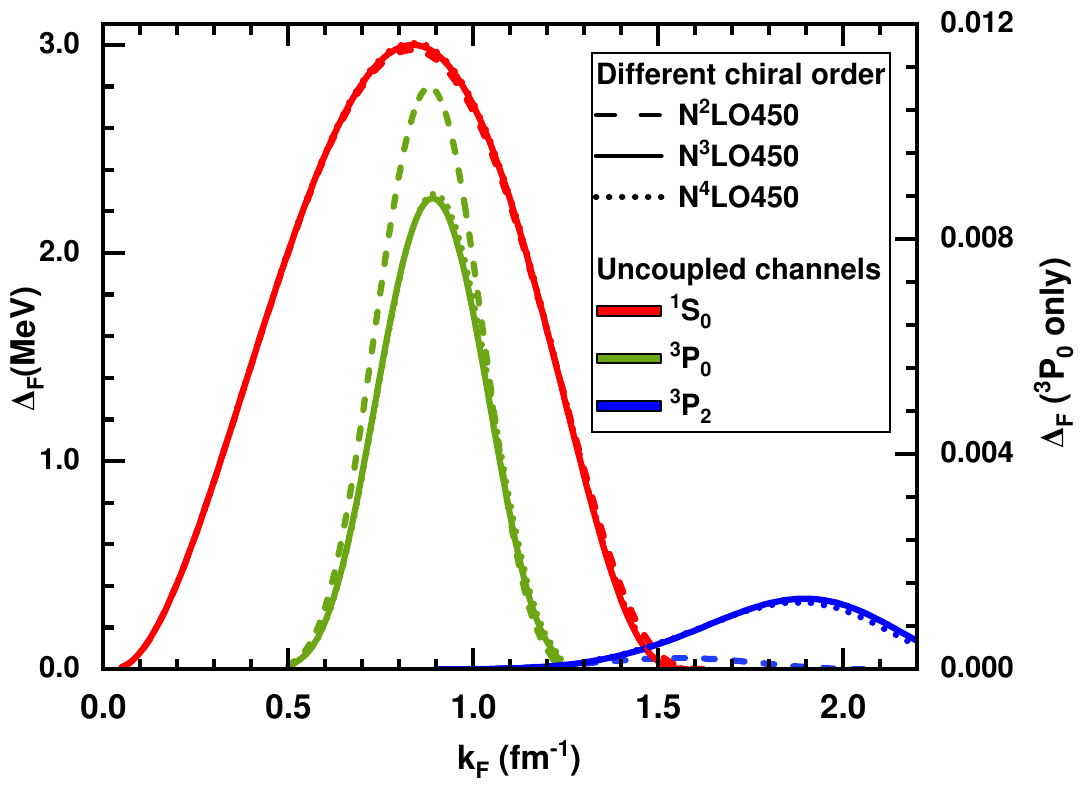}
			\caption{Pairing gaps as a function of Fermi momentum for uncoupled singlet and triplet states at different orders of the chiral expansion. Again, the verticle axis on the right applies only to the $^3$P$_0$ channel.}
			\label{Uncoup_channel_all_order}
		\end{figure}
	
		The results for uncoupled channels  , $^3$P$_0$, and $^3$P$_2$ are shown in Fig.~\ref{Uncoup_channel_all_order}.The $^1$S$_0$ BCS gap converges well already at N$^2$LO. This reflects the fact that the relevant nuclear interaction is tightly constrained by low-energy NN data at this  order~\cite{EMN17}. In contrast, the two triplet P-waves show more sensitivity to the chiral order, particularly across the transition from N$^2$LO to the next order, where the predictions essentially have converged to those at N$^4$LO. 
	
		At NLO, only the uncorrelated two-pion exchange (2PE) appears, which is insufficient to provide intermediate-range attraction of realistic strength. As we have known since the classic meson theory of nuclear forces~\cite{MHE87},  $\pi$-$\pi$ correlations and nucleon resonances are paramount for a realistic model of 2PE. In the chiral theory, these contributions are encoded in the subleading $\pi N$ vertices. The improvement found at N$^2$LO is entirely due to a better description of the 2PE contribution, which is responsible for the crucial intermediate-range attraction of the nuclear force.	Moving to N$^3$LO, additional two-pion exchange contributions appear, but the added precision allowed by 15 new short-range couplings has by far the largest impact on states up to $\ell = 2$.
	
		\subsection{\label{coup}Pairing gap in the $^3$PF$_2$ coupled channel} 
	
		\begin{figure}[h]
			\centering
			\includegraphics[width=0.5\textwidth]{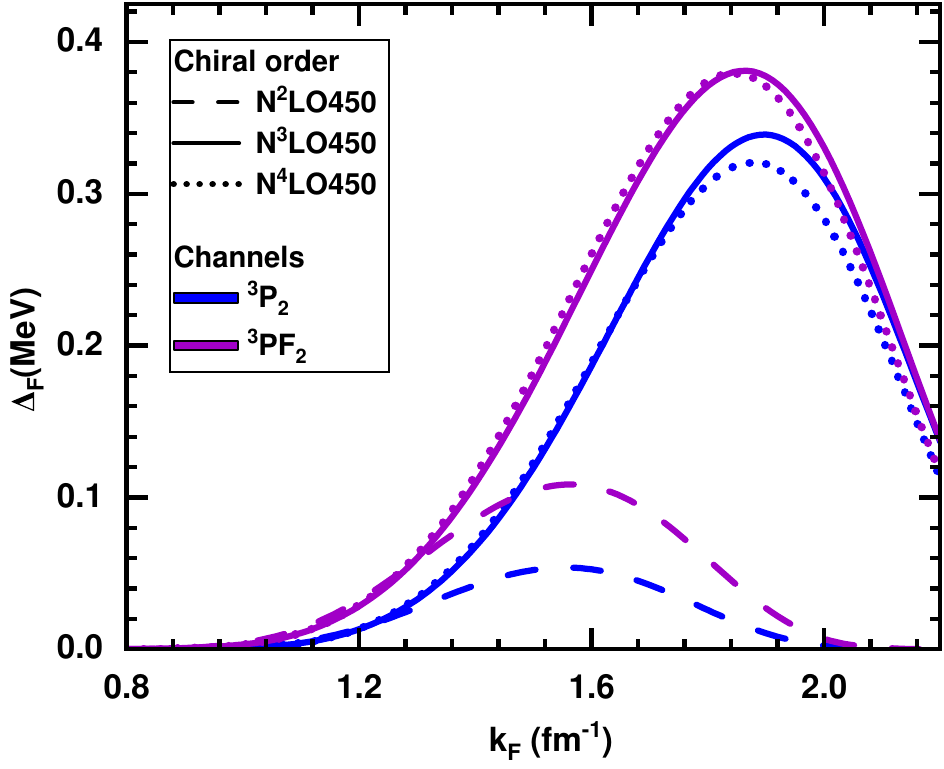}
			\caption{Order-by-order pairing gaps as a function of Fermi momentum for $^3$PF$_2$ and  $^3$P$_2$. See legend in the inset.}
			\label{Coup_and_uncoup_obo}
		\end{figure}

		Here, we focus our attention specifically on the pairing gap in the coupled $^3$PF$_2$ state. The details of our solution strategy for coupled systems is reported in the Appendix.
	
		We proceed with successive chiral orders, as shown in Fig.~\ref{Coup_and_uncoup_obo}. The gap begins to appear near $k_F \approx$ 1.0 fm$^{-1}$, enabled by the attraction that results from tensor and spin-orbit components of one-pion and two-pion exchange contributions at N$^2$LO~\cite{MS24}. Moving to the next order, the gap increases substantially in magnitude, while its maximum shifts toward higher densities. At higher densities, the inclusion of channel coupling appears to improve convergence towards the fifth order, relative to the uncoupled $^3$P$_2$ case.
	
		In Ref.~\cite{YSHFEZ23}, Yin {\it et al.} present an extensive order-by-order study of pairing gaps in symmetric and neutron matter. They use sets of semilocal potentials in coordinate and momentum space, and compare with Argonne $v_{18}$~\cite{APR98} results. They find that the gap in $^3$PF$_2$ calculated with the chiral interactions converges only at low density, where it agrees with the Argonne $v_{18}$ results. At high density, though, the chiral predictions do not converge and disagree with the Argonne $v_{18}$ findings. At this point, it's useful to recall that the high-momentum components of a potential are its most model dependent part. The relatively low deuteron $D$-state probabilities ($\approx 4.1$\% at N$^3$LO and N$^4$LO) of the potentials we use is a measure of their soft tensor force, which, in turn, reflects their nonlocal character. Our takeaway: although, for the high-density gaps, enhanced dependence on the NN potential, already at the BCS level, is to be expected due to the reduced robustness of the phase parameters near the pion production threshold, locality in the potential, especially the older hard interactions such as $v_{18}$, enhances this non-desirable feature.
	
	\section{\label{Bey_BCS}Medium effects} 
	
	Generally, the standard BCS approximation overestimates the paring gaps. However, there exist contradictory findings concerning the impact of 3NFs and other medium effects~\cite{PKW26, DRDDWPC16}. In Ref.~\cite{PC17}, the gap equation for the triplet P-waves in neutron matter was solved using $v_{18}$ and two alternative versions of the UIX 3NF. It seems that the two parameterizations of the Urbana 3NF give conflicting answers to the question of whether a finite gap even exists. A small fraction of the phenomenological repulsion in the original UIX interaction is already sufficient to close the gap. 
	
		\subsection{\label{3NF}Inclusion of the leading 3NF}
		
		\begin{figure} [h]
			\centering
			\includegraphics[width=0.7\textwidth]{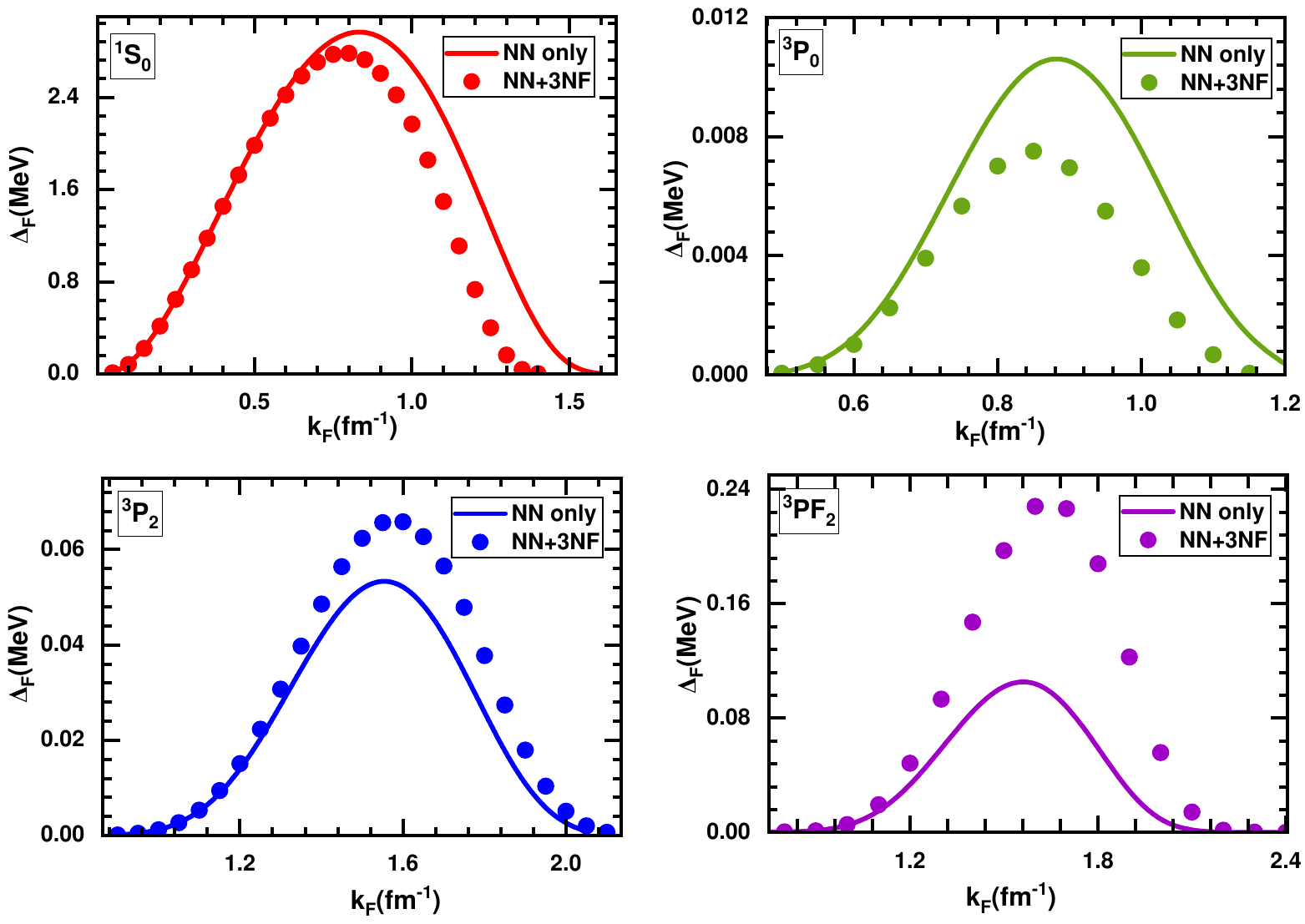}
			\caption{Pairing gap as a function of fermi momentum for  $\mathrm{N^2LO450}$  interaction in $^1$S$_0$ (red), $^3$P$_0$ (green), $^3$P$_2$ (blue), and the coupled $^3$PF$_2$ (purple). The solid line is for NN-only and filled circles for NN + 3NF.}
			\label{All_channel_3NF_N2LO}
		\end{figure}

		At this stage of progress in nuclear theory, the importance of including 3NF is established, and so is the significance of adopting consistent 2NF and 3NF at each order. This is the main strength of chiral EFT, where 2NF and 3NF can, in principle, be constructed on the same footing. At this time, though, only the results at N$^2$LO can be considered consistent and, thus, truly {\it ab initio}. This is because of standing problems with regularizing the 3NF at N$^3$LO and higher orders while maintaining chiral symmetry.  A first step towards deriving consistently regularized nuclear interactions in chiral EFT has been proposed in Refs.~\cite{KE23a,KE23b}, and requires the cutoff to be introduced already at the level of the effective Lagrangian, to which a path integral approach~\cite{KE23a} can then be applied to derive nuclear forces through the standard power counting of chiral EFT.
		
		For the above reason, we will investigate the role of the 3NF in neutron pairing with a fully consistent calculation at N$^2$LO. A consistent, though incomplete, framework can provide valuable insight.
		
		As shown in the first row of Fig.~\ref{All_channel_3NF_N2LO}, in $\mathrm{J}$ = 0,  the 3NF reduces the magnitude of the pairing gap at densities near and above its maximum, while shifting the peak towards lower densities. This suppression is more pronounced in $^3$P$_0$, indicating repulsive effect from the 3NF.
		
		 Pairing in $^3$P$_2$ and $\mathrm{^3PF_2}$, (second row of Fig.~\ref{All_channel_3NF_N2LO}), occurs at higher densities, enabled by attractive noncentral interaction components. Inclusion of the 3NF enhances the effective attraction, leading to an increase in the pairing gap. While the maximum gap increases by about 20\% in the uncoupled $^3$P$_2$, in the presence of coupling, it increases by more than a factor of two. 
		 
\begin{figure}[h]
		 	\centering
		 	\includegraphics[width=0.8\textwidth]{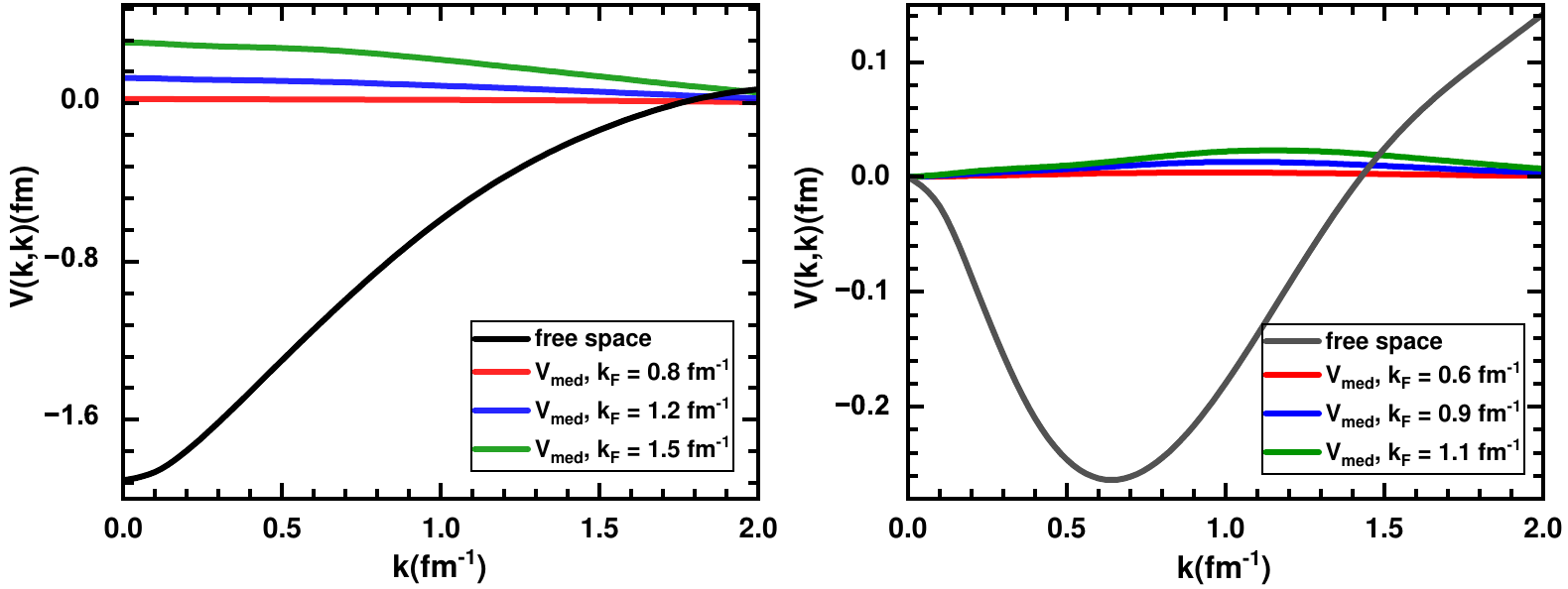} 
		 	\caption{Diagonal matrix elements in $^1$S$_0$, left panel, and $^3$P$_0$, right panel, with the free-space potential (solid black) and the effective density-dependent 3NF potential at three different densities.}
		 	\label{J0med}
		 \end{figure}

		 Next, we analyze these results in relation to specific components of the 2NF and the 3NF in the partial wave states considered in Fig.~\ref{All_channel_3NF_N2LO}, at densities that are especially relevant for those gaps. Figure~\ref{J0med} shows that the contribution in $^1$S$_0$ and $^3$P$_0$  from the density-dependent effective 3NF is repulsive, consistent with the suppression of the respective gaps. 
		 
		 \begin{figure}[h]
		 	\centering
		 	\includegraphics[width=0.4\textwidth]{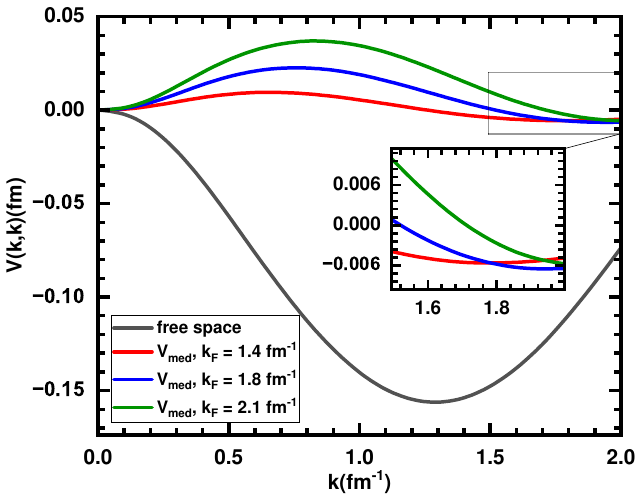}
		  	\includegraphics[width=0.4\textwidth]{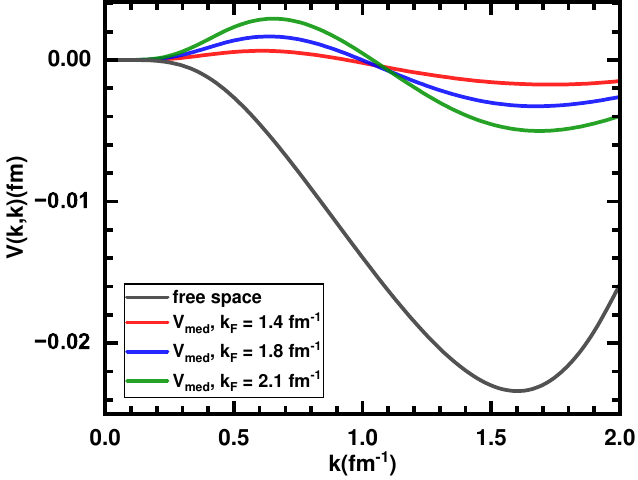}
		 	\caption{As in Fig.~\ref{J0med} for $^3$P$_2$, left panel, and $^3$F$_2$, right panel. The inset in the left frame is to facilitate viewing of a small attractive pocket at high momenta.}
		 	\label{J2med}
		 \end{figure}
		 
		 Gaps in P and F waves involve higher density as shown in Fig.~\ref{J2med}. In $^3$P$_2$, left panel, the density-dependent contribution is found to be mostly repulsive, aside from an attractive well near the relevant Fermi surfaces. In $^3$F$_2$, as well, the density dependent 3NF contribution turns attractive at the higher momenta. 
		 
		 \begin{figure}[h]
		 	\centering
		 	\includegraphics[width=0.96\textwidth]{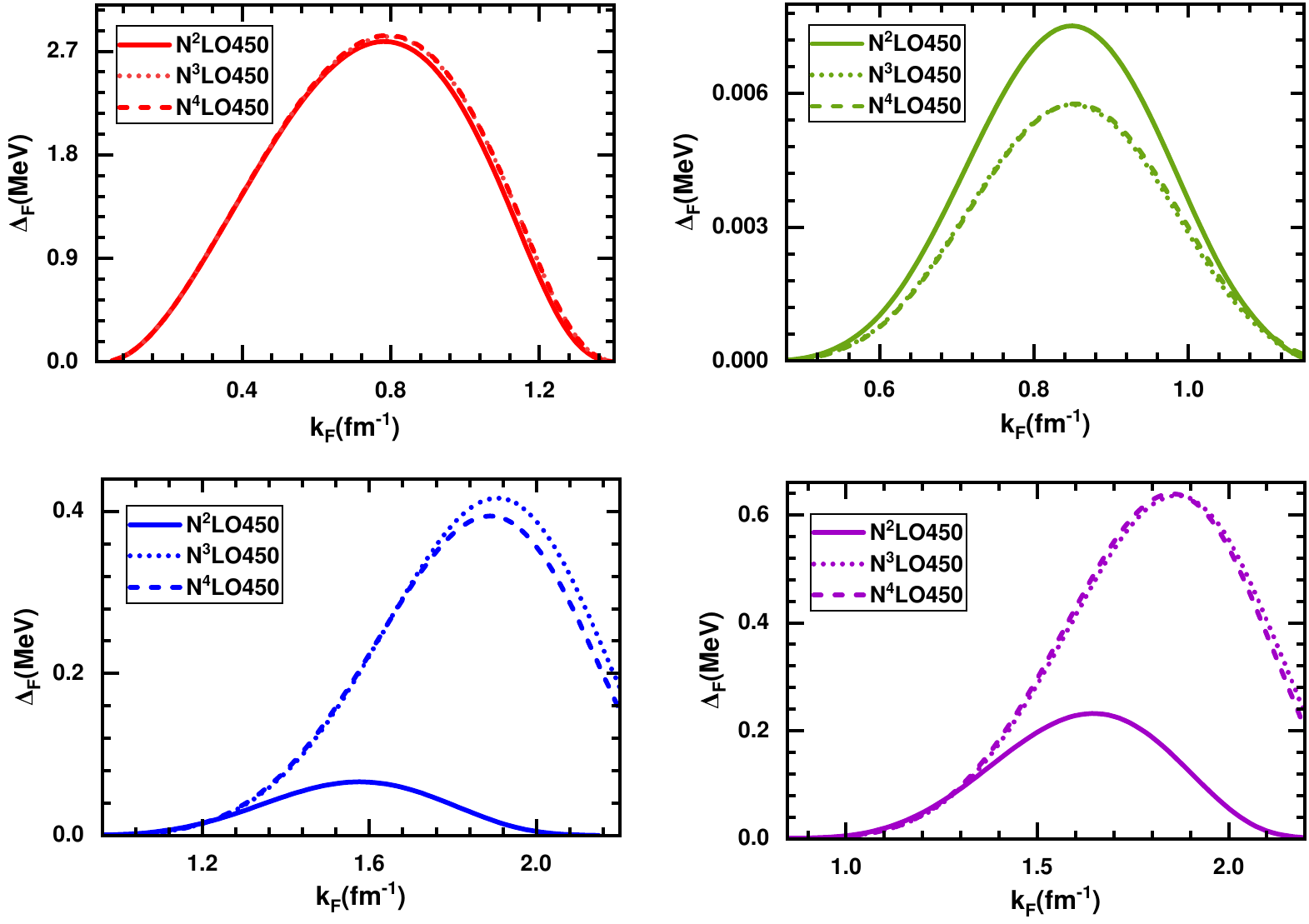}
		 	\caption{Pairing gap as a function of Fermi momentum for  N$^2$LO450  interaction in  $^1$S$_0$ (red), $^3$P$_0$ (green) and $^3$P$_2$ (blue), and the coupled $^3$PF$_2$ (purple). In each of the four panels, the 2NF at N$^2$LO, N$^3$LO, and N$^4$LO (see inset) is supplemented by the leading 3NF.}
		 	\label{All_channel_3NF_all}
		 \end{figure}
		 
		 For illustration purposes only, we also include results with the 2NF at N$^3$LO and N$^4$LO, supplemented by the leading 3NF, see Fig.~\ref{All_channel_3NF_all}. The leading 2NF does not impact the convergence pattern of the results with the three NN potentials, but, again, additional developments are needed to remove the inconsistency between the 2NF and the 3NF at fourth order and above.
		 
		 \subsection{\label{Inmed_corr}Effective mass correction} 
		 
		 The energy denominator in Eq.~(\ref{eq:gap}) contains the crucial information about the in-medium propagation of paired neutrons. To account for self-energy corrections, we replace the physical neutron mass with an effective, density dependent  but momentum-independent mass, which encodes complex physical aspects of the system. We recall that a momentum-independent effective mass was found to be a reasonable choice for softer interactions, in contrast to harder potentials, which bring in high-momentum components~\cite{Heb+2009}. Our effective mass is obtained through a self-consistent calculation of the energy per neutron, which generates, at the same time, the single-neutron potential as well as its parabolic parametrization:
		 \begin{equation}
		 	\label{usp}
		 	U(k) = \Big ( \frac{m-m^*}{m m^*} \Big ) \frac{k^2}{2} + U_0 \; ,
		 \end{equation}
		 where $m^*$ is the effective in-medium mass and $U_0$ is a constant.
		 
		 \begin{figure}[h]
		 	\centering
		 	\includegraphics[width=0.9\textwidth]{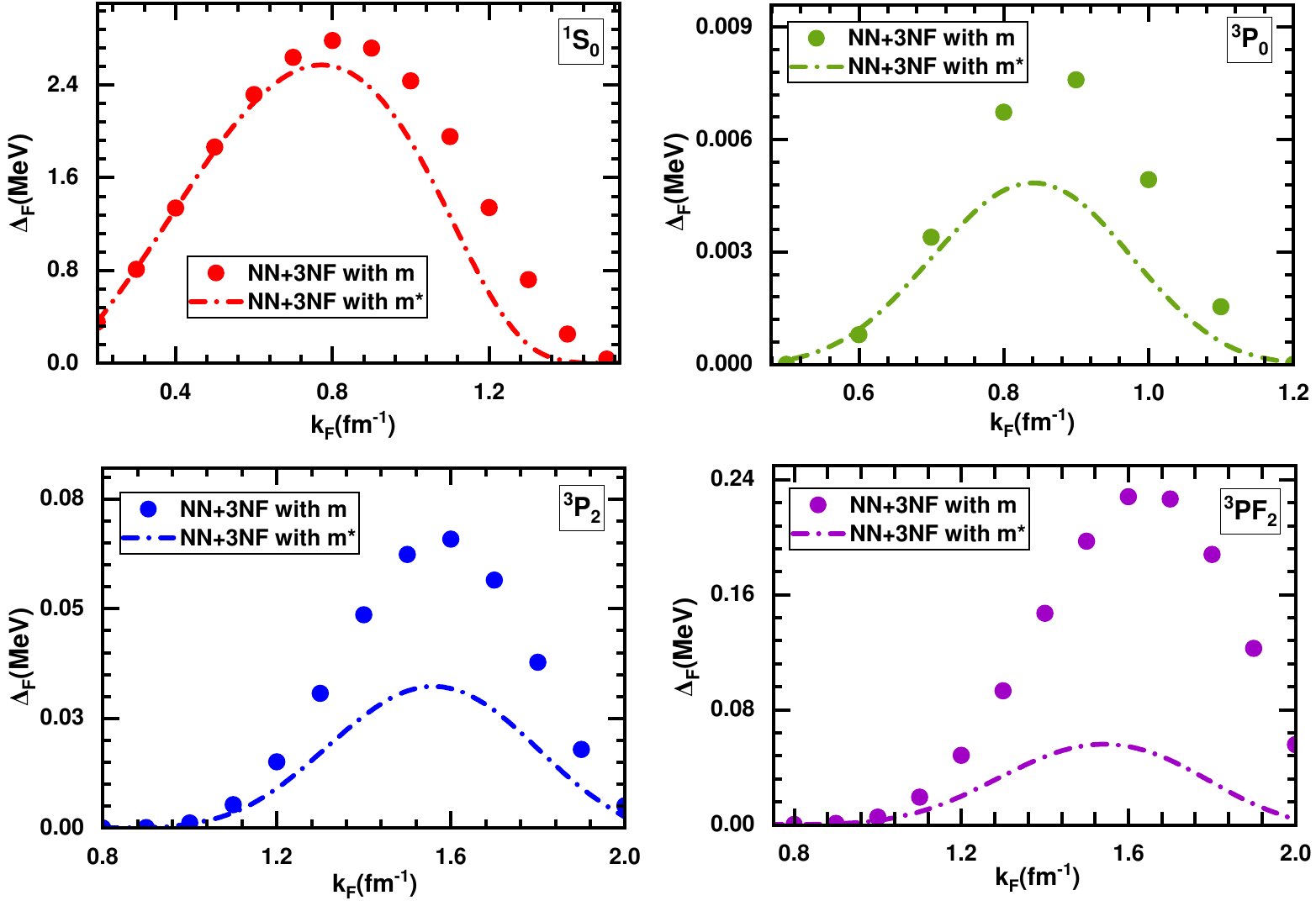}
		 	\caption{Pairing gap for coupled and uncoupled channel as a function of fermi momentum at chiral order N$^2$LO450. Uncoupled channels: $^1$S$_0$ (red), $^3$P$_0$ (green) and $^3$P$_2$ (blue) and coupled channel $^3$PF$_2$ (purple) are represented by solid circle for NN+3NF with free mass and dashed-dotted line for NN+3NF with effective mass.}
		 	\label{3NF_with_eff_mass}
		 \end{figure}
		 
		 In all cases considered in Fig.~\ref{3NF_with_eff_mass}, the effecive mass correction induces suppression of the gap.
		 The suppression is relatively small for $^1$S$_0$ and become progressively larger as the relevant densities increase. The reduction of the gap reflects corresponding reduction in the spectral strength of the propagating quasiparticle~\cite{Heb+2009, MHF14}. This large suppression will be revisited going beyond the effective mass approximation.

	\section{\label{Conc}Summary and conclusions} 
		 
	We carried out calculations of BCS pairing gaps employing Khodel's method for $^1$S$_0$, $^3$P$_0$, $^3$P$_2$, and the coupled channel $^3$PF$_2$. We used high-quality chiral NN potentials of order N$^2$LO, N$^3$LO and N$^4$LO with 450~MeV momentum cut-off.  As expected, pairing in $^1$S$_0$ dominates at low density, whereas the triplet states take over at the higher densities.
		 
	Our main takeaways are as follow:
	\begin{itemize}
	 	\item
	 	The $^1$S$_0$ neutron pairing gap is agreed upon reasonably well across potential models at the BCS level. We find that it converges well up to fifth order in the chiral perturbation expansion.
	 	\item
	 	The gaps in the triplet P-waves, coupled or uncoupled, show large variations across the N$^2$LO-N$^3$LO transition, at which point they have essentially reached  their fifth-order values. 
	 	\item 
	 	Based on comparisons with the current literature, softer potentials predict gaps with better chiral convergence properties. 
	 	\item
	 	With the exception of $^1$S$_0$, all gaps in J=0 and J=2 which we have considered display a strong response to the inclusion of 3NF and a density-dependent effective mass in the single-particle energy.
	 	\item
	 	For triplet P-waves, the status is generally unsettled beyond BCS, a lot more so with hard phenomenological NN potentials supplemented by phenomenological 3NFs,which, we suggest, is an outdated paradigm. The best way to move forward is to remain within a set of internally consistent, preferably soft 2NF and consistent 3NF, as far as one can.
	 	\item 
	 	Other medium and correlation effects should be considered, which will be part of a continuing work. With these and forthcoming results, we will begin sampling the sensitivity of the neutron star outer core to details of the triplet pairing in the equation of state.
	\end{itemize}

\section*{ACKNOWLEDGMENTS}

The authors gratefully acknowledge support by the U.S. Department of Energy, Office of Science,
Office of Basic Energy Sciences, under Award No.
DE-FG02-03ER41270.

	\appendix*
	\section{Numerical details}
		 All calculations are performed with 250 quadrature points, with higher density distributed symmetrically about the Fermi momentum, and upper integration limit equal to 6~fm$^{-1}$. Under these conditions, the results are robust and converge rapidly.
			 
		 \subsection{Khodel's treatment of a near-singular kernel}
		 \label{app:khodel-problem}
		 
		 For a single uncoupled partial wave, and using a free single-particle spectrum, the BCS gap equation [Eq.~(\ref{eq:gap}) of the main text] reads
		 \begin{equation}
		 	\Delta(k)
		 	= -\frac{1}{\pi}\int_{0}^{\infty}\! d{k}'\,k'^{2}\,
		 	\frac{v(k,k')\,\Delta(k)}
		 	{\bigl[\xi^{2}(k')) + \Delta^{2}(k')\bigr]^{1/2}} ,
		 	\label{eq:app-gap}
		 \end{equation}
		 where $v(k,k')$ is the partial-wave matrix element of the bare NN interaction and
		 \begin{equation}
		 	\xi^{2}(k)
		 	= \bigl[\,\varepsilon(k) - \varepsilon(k_F)\,\bigr]^{2}
		 	\label{eq:app-xi}
		 \end{equation}
		 is the squared single-particle energy measured relative to the Fermi energy, with $\varepsilon(k)$ the free single-particle spectrum. The denominator
		 $[\xi^{2}(k')+\Delta^{2}(k')]^{1/2}$ is the quasiparticle energy.
		 
		 The difficulty is the behaviour of the integrand near the Fermi surface. As $k'\!\to\!k_{F}$ one has
		 $\xi(k')\!\to\!0$, so the denominator collapses to
		 $\Delta(k_F)\equiv\Delta_F$, which itself is a small quantity (a few MeV or less, and essentially zero in weak-coupling channels). The integrand therefore develops a sharp, near-singular peak at $k' = k_F$. A direct
		 iteration of Eq.~(\ref{eq:app-gap}) then requires extremely fine momentum grids around $k_F$ or dedicated treatment
		 of the quasi-singularity, and becomes most unstable in the channels with the smallest gaps.
		 
		 \subsubsection{Decomposition of the interaction}
		 \label{app:khodel-decomp}
		 Khodel's method removes the quasi-singularity by construction. The interaction matrix element is split into a separable term and a remainder $W(k,k')$,
		 \begin{equation}
		 	v(k,k') = v_F \phi(k) \phi(k') + W(k,k') ,
		 	\label{eq:app-decomp}
		 \end{equation}
		 where the shape factor and the on-shell strength are defined by
		 \begin{equation}
		 	\phi(k) = \frac{v(k,k_F)}{v_F} ,
		 	\qquad
		 	v_F = v(k_f,k_F) .
		 	\label{eq:app-phi}
		 \end{equation}
		 With these definitions the remainder obeys the critical condition
		 \begin{equation}
		 	W(k,k_F) = W(k_F,k') = 0 ,
		 	\qquad 
		 	\forall k, k' .
		 	\label{eq:app-Wcond}
		 \end{equation}
		 That is, $W$ vanishes whenever either momentum argument equals the Fermi momentum. Consequently the part of the kernel that gives near-singular denominator goes to zero at $k' = k_F$, exactly where the denominator is smallest. The singular and the smooth pieces of the problem are thereby
		 separated: the singular behaviour is carried by the separable term, whose momentum dependence is known analytically, while the remainder enters only through a non-singular integral.
		 
		 \subsubsection{\label{app:khodel-shape}Shape function and the two working equations}
		 
		  Next, Khodel introduces the dimensionless shape function, defined as the gap normalised to its value at the Fermi surface,
		 \begin{equation}
		 	\chi(k) = \frac{\Delta(k)}{\Delta_F} ,
		 	\qquad
		 	\chi(k_F) = 1 .
		 	\label{eq:app-chi}
		 \end{equation}
		 The key observation is that $\chi(k)$ is nearly insensitive to the actual value of $\Delta_F$. This separation of shape of the gap from its magnitude allows Eq.~(\ref{eq:app-gap}) to be rewritten as a managable pair:
		 \begin{align}
		 	-\frac{v_F}{\pi}\int_{0}^{\infty}\! \ dk'\,\ k'^{2}\,
		 	\frac{\phi(k')\,\chi(k')}
		 	{\bigl[\xi^{2}(k') + {\Delta_F}^2\,\chi^{2}(k')\bigr]^{1/2}}
		 	&= 1 
		 	\label{eq:app-A}\\[4pt]
		 	\chi(k)
		 	= \phi(k) - \frac{1}{\pi}\int_{0}^{\infty}\! \ dk' \,\ k'^{2}\,
		 	\frac{W(k,k')\,\chi(k')}
		 	{\bigl[\xi^{2}(k') + {\Delta_F}^2\,\chi^{2}(k')\bigr]^{1/2}} .
		 	\label{eq:app-B}
		 \end{align}
		 Equation~(\ref{eq:app-A}) is a non-linear algebraic equation for the single number $\Delta_F$ which, once $\chi$ is known, reduces to a one-dimensional root-finding problem. Equation~(\ref{eq:app-B}) is a quasi-linear integral equation for
		 $\chi(k)$; because the remainder $W$ vanishes at the Fermi surface, cf. Eq.~(\ref{eq:app-Wcond}), its integrand is non-singular everywhere and the equation can be solved with standard quadrature and matrix inversion techniques.

\begin{figure}[h]
		 	\centering
		 	\includegraphics[width=0.7\textwidth]{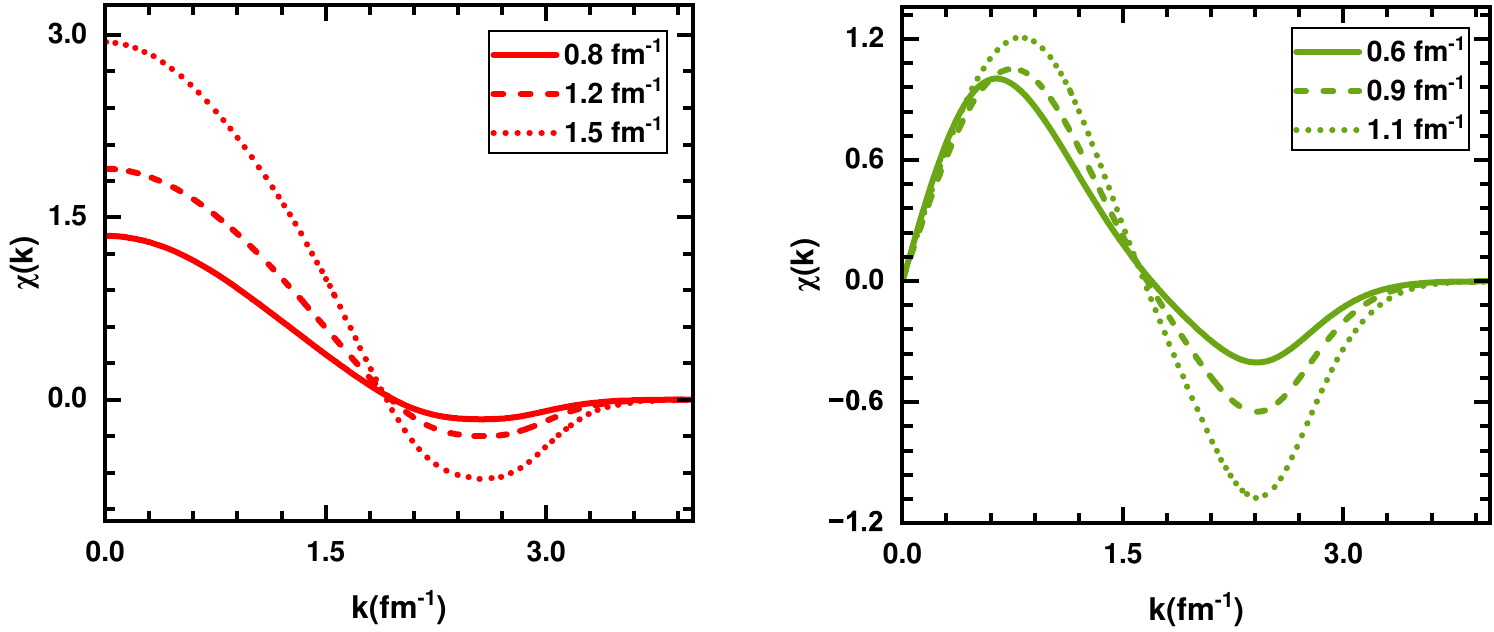}\hfill
                          \includegraphics[width=0.7\textwidth]{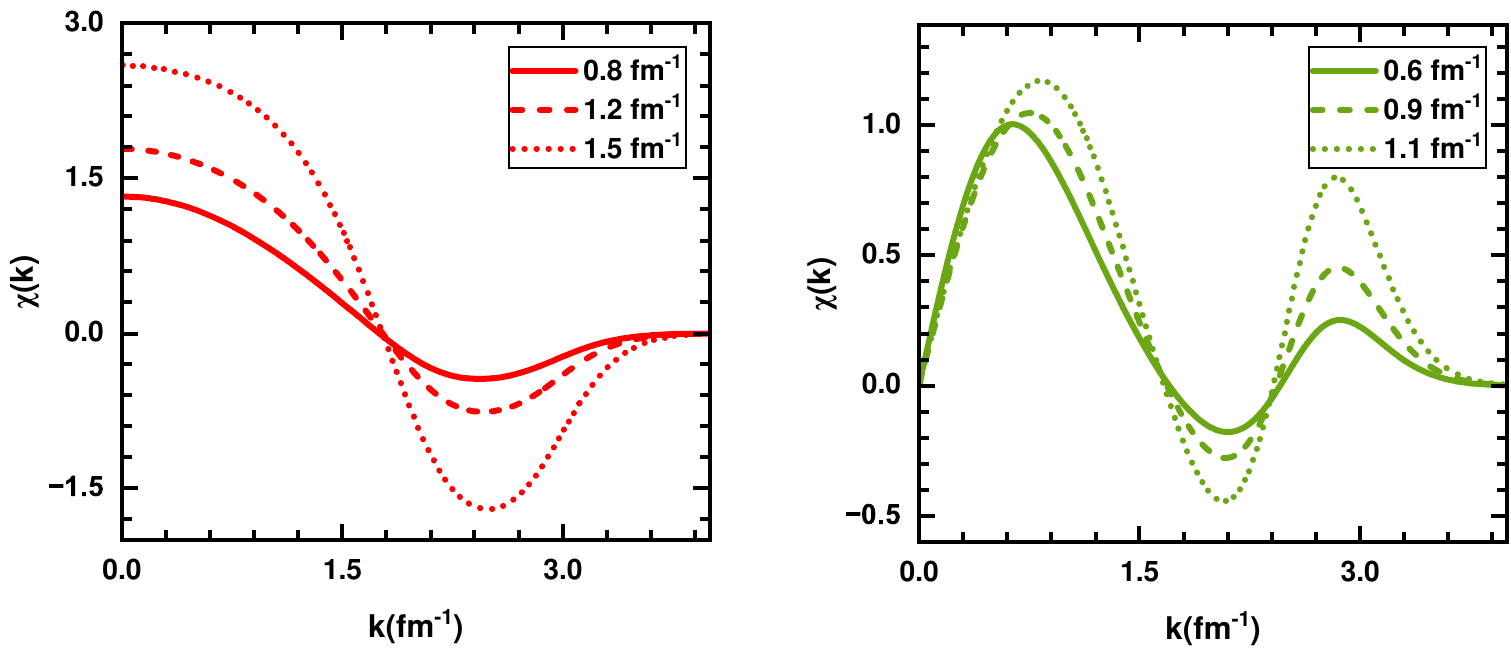}\hfill
		 	 \includegraphics[width=0.7\textwidth]{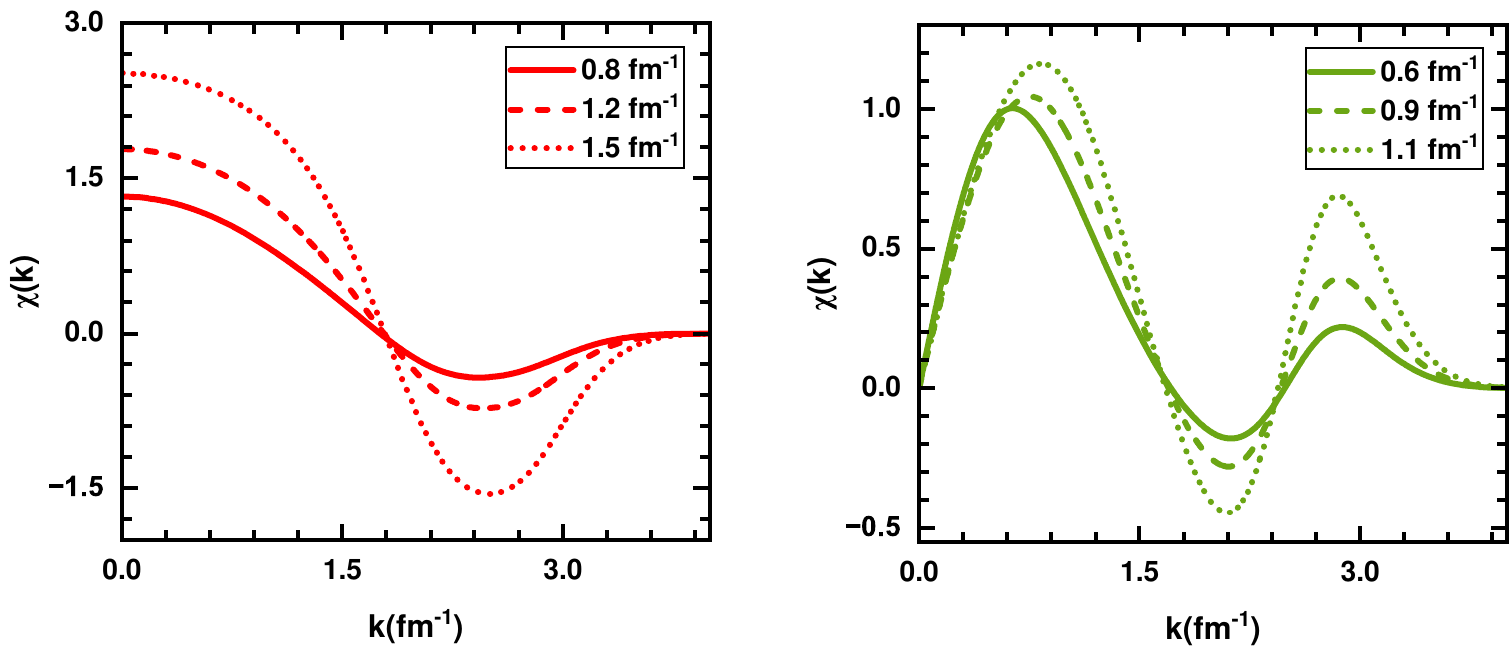}\hfill
		 	\caption{Shape function $\chi(k)$ for $^1$S$_0$ (left, red) and $^3$P$_0$ (right, green), from N$^2$LO (first row) to N$^4$LO (third row), at the densities indicated in the insets.}
		 	\label{chi_0}
		 \end{figure}

		In Fig.~\ref{chi_0}, we show the shape function $\chi(k)$ for $^1$S$_0$ (red) and $^3$P$_0$ (green), from N$^2$LO (top row) to N$^4$LO (bottom row), at the indicated densities. The change of sign at the first zero of the shape function reflects the gap closure condition implicit in Eq.~(\ref{eq:app-A}).

		 \subsubsection{Iteration scheme}
		 \label{app:khodel-iter}
		 Equations~(\ref{eq:app-A}) and~(\ref{eq:app-B}) are solved
		 self-consistently on a fixed momentum grid $\left\lbrace k_j\right\rbrace $
		 with quadrature weights $\left\lbrace h_j\right\rbrace $, as follows.
		 \begin{enumerate}
		 	\item \textbf{Initialize.} Start from
		 	Eq.~(\ref{eq:app-B}) and replace the gap term
		 	$\Delta_{F}$ $\chi(k)$ in the denominator by a small constant $\Delta_{0}$. This linearises the equation and lets the
		 	kernel be written as the matrix
		 	\begin{equation}
		 		A^{(0)}_{ij} = \frac{1}{\pi}\,
		 		\frac{W_{ij}} {\bigl[{\xi_i}^2 + \Delta_{0}^{2}\bigr]^{1/2}}\,
		 		\ {k_j}^2 \,\ h_j \,
		 		\label{eq:app-matrix}
		 	\end{equation}
		 	with $W_{ij}\equiv W(k_i, k_j)$ and
		 	$\xi_i \equiv \xi(k_i)$.
		 	
		 	\item \textbf{First shape function.} Solve the resulting linear system for the first approximation of the shape function by matrix inversion,
		 	\begin{equation}
		 		\chi^{(1)} = \bigl[\,\mathbb{I} + A^{(0)}\,\bigr]^{-1}\phi ,
		 		\label{eq:app-chi1}
		 	\end{equation}
		 	where $\phi$ is the vector
		 	$\phi_i = \phi(k_i)$ and $\mathbb{I}$ the identity matrix.
		 	
		 	\item \textbf{First gap.} Substitute $\chi^{(1)}$ into the algebraic equation~(\ref{eq:app-A}) and solve for $\Delta_F$ with a one-dimensional root-finder, giving $\Delta_F ^{(1)}$.
		 	
		 	\item \textbf{Iterate.} Rebuild the matrix~(\ref{eq:app-matrix}) using the updated $\chi^{(1)}$ and $\Delta_F ^{(1)}$ in the
		 	denominator, repeat the inversion to obtain $\chi^{(2)}$, and then $\Delta_F ^{(2)}$ from Eq.~(\ref{eq:app-A}).
		 	
		 	\item \textbf{Convergence.} Continue until the gap at the Fermi surface is stable,
		 	\begin{equation}
		 		\bigl|\,\Delta_F ^{(n)} - \Delta_F ^{(n-1)}\,\bigr| < \epsilon ,
		 		\label{eq:app-conv}
		 	\end{equation}
		 	for a prescribed tolerance $\epsilon$.
		 \end{enumerate}
		 
		 With the quasi-singularity treated as explained above, the scheme converges rapidly. We find that a grid of 250 quadrature points is a good compromise between accuracy and computational cost. Grids with lower density are generally adequate but become unreliable near the onset and closure of the gap.

		 \subsection{Coupled channels}
		 
		 Here, we extend the previous scheme to a coupled pair of partial waves at fixed total angular momentum $\mathbf{J}$, such as the $\mathrm{^3P_2\!-\!^3F_2}$ channel, following the partial-wave formulation of Khodel~\textit{et al.}~\cite{KKC96} as reviewed in Ref.~\cite{F16}.
		 
		 \subsubsection{Partial-wave decomposition and the angle-average approximation}
		 \label{app:khodelB-decomp}
		 
		 Written in terms of the full NN potential $\langle \mathbf{k}|V|\mathbf{k'}\rangle$, the BCS gap equation reads
		 \begin{equation}
		 	\Delta(\mathbf{k}) = -\sum_{\mathbf{k'}} \langle \mathbf{k}|V|\mathbf{k'}\rangle\,
		 	\frac{\Delta(\mathbf{k'})}{2E(\mathbf{k'})} ,
		 	\qquad
		 	E(\mathbf{k})^{2} = \xi(\mathbf{k})^{2} + |\Delta(\mathbf{k})|^{2} .
		 	\label{eq:appB-gap-full}
		 \end{equation}
		 Both the interaction and the gap function are expanded in partial waves,
		 \begin{align}
		 	\langle \mathbf{k}|V|\mathbf{k'}\rangle
		 	&= 4\pi \sum_{\ell} (2\ell+1)\, \mathrm{P}_{\ell}(\hat{\mathbf{k}}\cdot\hat{\mathbf{k'}})\,
		 	V_{\ell}(k,k') ,
		 	\label{eq:appB-Vdecomp}\\
		 	\Delta(\mathbf{k})
		 	&= \sum_{\ell m} \sqrt{\frac{4\pi}{2\ell+1}}\, \mathrm{Y}_{\ell m}(\hat{\mathbf{k}})\,
		 	\Delta_{\ell m}(k) ,
		 	\label{eq:appB-gapdecomp}
		 \end{align}
		 where $Y_{\ell m}(\hat{\mathbf{k}})$ are spherical harmonics, $\ell$ and $m$ label the orbital angular momentum and its projection, and $P_{\ell}$ is a Legendre polynomial. After performing the angle-average approximation, the gap equation for total angular momentum $\mathbf{J}=\mathbf{\ell}+\mathbf{S}$ (including spin $\mathbf{S}$) takes the form
		 \begin{equation}
		 	\Delta_{\ell}^{j} (k)
		 	= \sum_{\ell'} \frac{(-1)^{\Lambda}}{\pi}
		 	\int \ dk'\, V_{\ell \ell'}^{j}(k,k')\,
		 	\frac{\Delta_{\ell'}^{j}(k')}{E(k')}\, k'^{2} ,
		 	\qquad \Lambda = 1 + \frac{\ell-\ell'}{2} ,
		 	\label{eq:appB-217}
		 \end{equation}
		 with $E(k)^{2} = \xi(k)^{2} + \sum_{j\ell} \Delta_\ell ^{j}(k)^{2}$. For the coupled $\mathrm{^3P_2\!-\!^3F_2}$ channel there are two orbital values, $\ell = 1$ (P) and $\ell' = 3$ (F), coupled through Eq.~(\ref{eq:appB-217}). Gaps with different $\ell$ and $j$ are formally coupled through the energy denominator $E(k')$; following the fact that different partial waves act predominantly on non-overlapping density intervals, which allows the coupled channels to be organized into the auxiliary-potential form below.
		 
		 \subsubsection{\label{app:khodelB-aux}Auxiliary potential and the coupled working equations}
		 		 
		 As in the uncoupled case, an auxiliary potential $W_{\ell \ell'}$ is introduced by subtracting a separable piece from each partial-wave matrix element.
		 \begin{equation}
		 	W_{\ell \ell'}(k,k')
		 	= V_{\ell \ell'}(k,k')
		 	- v_{\ell \ell'}\, \phi_{\ell \ell'}(k)\, \phi_{\ell \ell'}(k') ,
		 	\label{eq:appB-218}
		 \end{equation}
		 with
		 \begin{equation}
		 	\phi_{\ell \ell'}(k) = \frac{V_{\ell \ell'
		 			}(k,k_F)}{V_{\ell \ell'}(k_F,k_F)} ,
		 	\qquad
		 	v_{\ell \ell'} = V_{\ell \ell'}(k_F,k_F) .
		 	\label{eq:appB-phill}
		 \end{equation}
		 so that, exactly as in the uncoupled case, $W_{\ell \ell'}(k,k')$ vanishes whenever either momentum equals $k_F$. With this decomposition the coupled gap equations~(\ref{eq:appB-217}) can be rewritten as
		 \begin{equation}
		 	\Delta_{\ell}(k)
		 	- \sum_{\ell'} (-1)^{\Lambda}
		 	\int \ d\tau'\, W_{\ell \ell'}(k,k')\,
		 	\frac{\Delta_{\ell'}(k')}{E(k')}
		 	= \sum_{\ell'} D_{\ell \ell'}\, \phi_{\ell \ell'}(k) ,
		 	\qquad \ d\tau = \frac{k^{2}\, dk} {\pi} ,
		 	\label{eq:appB-219}
		 \end{equation}
		 where the coefficients $D_{\ell \ell'}$ satisfy the algebraic condition
		 \begin{equation}
		 	D_{\ell \ell'}
		 	= (-1)^{\Lambda}\, v_{\ell \ell'}
		 	\int \ d\tau\, \phi_{\ell \ell'}(k)\,
		 	\frac{\Delta_{\ell'}(k)}{E(k)} .
		 	\label{eq:appB-220}
		 \end{equation}
		 The gap in each orbital channel is then expressed through the coupled shape functions $\chi_{\ell} ^{\ell_1 \ell_2}(k)$,
		 \begin{equation}
		 	\Delta_{\ell}(k) = \sum_{\ell_1 \ell_2} D_{\ell_1 \ell_2}\, \chi_{\ell} ^{\ell_1 \ell_2}(k) ,
		 	\label{eq:appB-221}
		 \end{equation}
		 where $\chi_{\ell} ^{\ell_1 \ell_2}(k)$ obeys the quasi-linear integral equation
		 \begin{equation}
		 	\chi_{\ell}^{\ell_1 \ell_2}(k)
		 	- \sum_{\ell'} (-1)^{\Lambda}
		 	\int \ d\tau'\, W_{\ell \ell'}(k,k')\,
		 	\frac{\chi_{\ell'}^{\ell_1 \ell_2}(k')}{E(k')}
		 	= \delta_{\ell \ell_1}\, \phi_{\ell_1 \ell_2}(k) .
		 	\label{eq:appB-222}
		 \end{equation}
		 Equations~(\ref{eq:appB-220})--(\ref{eq:appB-222}) are the coupled-channel analogues of Eqs.~(\ref{eq:app-A}) and~(\ref{eq:app-B}): Eq.~(\ref{eq:appB-220}) is algebraic in the small matrix $D_{\ell \ell'}$, while Eq.~(\ref{eq:appB-222}) is a non-singular integral equation for the shape functions. Since $\mathrm{W}_{\mathrm{ll'}}$ vanishes on Fermi surface, $\chi_{\ell} ^{\ell_1 \ell_2}(k)$ is only weakly sensitive to the actual gap magnitude, which justifies replacing $E(k')$ in Eq.~(\ref{eq:appB-222}) by $\sqrt{\xi(k')^{2}+\delta^{2}}$ for a small trial constant $\delta$ when evaluating the first approximation,
		 \begin{equation}
		 	\chi_{\ell}^{\ell_1 \ell_2}(k)
		 	- \sum_{\ell'} (-1)^{\Lambda}
		 	\int \ d\tau'\, W_{\ell \ell'}(k,k')\,
		 	\frac{\chi_{\ell'}^{\ell_1 \ell_2}(k')}{\sqrt{\xi(k')^{2}+\delta^{2}}}
		 	= \delta_{\ell \ell_1}\, \phi_{\ell_1 \ell_2}(k) .
		 	\label{eq:appB-223}
		 \end{equation}
		Naturally, 
 		\begin{equation}
			\Delta_{F}^{\ell} = \Delta_{\ell}(k_F) \; .
		\end{equation}	 

		 \subsubsection{\label{app:khodelB-iter}Self-consistent iteration scheme}
		 		 
		 Equations~(\ref{eq:appB-220}), (\ref{eq:appB-221}), and (\ref{eq:appB-222}) [with Eq.~(\ref{eq:appB-223}) used for the first pass are solved self-consistently on a fixed momentum grid, in a three-quantity cycle among the shape function $\chi$, the coefficient matrix $D$, and the gap $\Delta$, as follows.
		 \begin{enumerate}
		 	\item \textbf{Initialise.} Using Eq.~(\ref{eq:appB-223}), with $E(k')$ replaced by the trial denominator $\sqrt{\xi(k')^{2}+\delta^{2}}$, evaluate the shape functions $\chi_{\ell} ^{\ell_1 \ell_2}(k)$ for all channel pairs $(\ell_1,\ell_2)$ by matrix inversion, exactly as for the single matrix $A^{(0)}$ in the single-channel case.
		 	
		 	\item \textbf{First coefficients.} Use the resulting $\chi_{\ell} ^{\ell_1 \ell_2}$ together with a trial gap in Eq.~(\ref{eq:appB-220}) to evaluate the coefficient matrix $D_{\ell \ell'}$.
		 	
		 	\item \textbf{First gap.} Combine $D_{\ell \ell'}$ and $\chi_{\ell}^{\ell_1 \ell_2}$ in Eq.~(\ref{eq:appB-221}) to obtain the first approximation of the gap in each orbital channel, $\Delta_{\ell}(k)$.
		 	
		 	\item \textbf{Iterate.} Use the updated gap to recompute $E(k')$ in Eq.~(\ref{eq:appB-222}), solve again for $\chi_{\ell} ^{\ell_1 \ell_2}$, update $D_{\ell \ell'}$ from Eq.~(\ref{eq:appB-220}), and obtain the next approximation of $\Delta_{\ell}(k)$ from Eq.~(\ref{eq:appB-221}).
		 	
		 	\item \textbf{Convergence.} Repeat the $\chi \!\to\! D \!\to\! \Delta$ cycle until the gap at the Fermi momentum is stable to the prescribed tolerance, as in Eq.~(\ref{eq:app-conv}).
		 \end{enumerate}
		 This self-consistent cycle is the direct coupled-channel generalisation of the single-channel iteration of Appendix~A: the shape function, the coefficient matrix, and the gap play the roles of $\chi$, $\Delta_F$, and the matrix inversion step, respectively, but each now carries the additional orbital indices needed to describe the $\mathrm{^3P_2\!-\!^3F_2}$ tensor coupling. Because $W_{\ell \ell'}$ vanishes on the Fermi surface for every pair $(\ell,\ell')$, the numerical stability achieved in the uncoupled case is preserved, and the scheme converges with a comparable number of quadrature points.

\bibliography{bibRM}

\end{document}